%% file: main.tex
\documentclass[conference]{IEEEtran}

\usepackage{cite}
\usepackage{amsmath,amssymb,amsfonts}
\usepackage{algorithmic}
\usepackage{graphicx}
\usepackage{textcomp}
\usepackage{xcolor}
\usepackage{url}
\usepackage{listings}
\usepackage{caption}
\usepackage{subcaption}
\usepackage{booktabs}
\usepackage{multirow}
\usepackage{arydshln}

\definecolor{codebg}{rgb}{0.95,0.95,0.96}
\definecolor{codegreen}{rgb}{0.0,0.45,0.0}
\definecolor{codegray}{rgb}{0.45,0.45,0.45}
\definecolor{codeblue}{rgb}{0.1,0.1,0.6}

\lstdefinestyle{bashstyle}{
    language=bash,
    basicstyle=\ttfamily\footnotesize,
    backgroundcolor=\color{codebg},
    commentstyle=\color{codegray}\itshape\scriptsize,
    keywordstyle=\color{codeblue}\bfseries,
    stringstyle=\color{codegreen},
    breaklines=true,
    frame=single,
    rulecolor=\color{gray!60},
    captionpos=t,
    morekeywords={python,python3,spa},
    deletekeywords={type},
    showstringspaces=false,
    xleftmargin=2pt,
    xrightmargin=2pt,
    aboveskip=4pt,
    belowskip=4pt,
}
\usepackage{tikz}
\usetikzlibrary{positioning, fit, arrows.meta, shapes.geometric, calc, backgrounds}
\def\BibTeX{{\rm B\kern-.05em{\sc i\kern-.025em b}\kern-.08em
    T\kern-.1667em\lower.7ex\hbox{E}\kern-.125emX}}
\begin{document}

\long\def\authornote#1{%
  \leavevmode\unskip\raisebox{-3.5pt}{\rlap{$\scriptstyle\diamond$}}%
     \marginpar{\raggedright\hbadness=10000
         \def\baselinestretch{0.8}\tiny
         \it #1\par}}
\newcommand{\karthik}[1]{\authornote{KP: #1}}
\newcommand{\mohsen}[1]{\authornote{MS: #1}}
\newcommand{\technique}{\textit{CARVE}}
\newcommand{\TC}[1]{\textcolor{red}{#1}}
\newcommand{\circnum}[1]{\tikz[baseline=(char.base)]{
  \node[circle,fill=black,text=white,inner sep=2pt,font=\scriptsize\bfseries] (char) {#1};}}

\title{Compiler-Assisted Resilience for Vehicle Embedded Systems}

\author{\IEEEauthorblockN{Mohsen Salehi}
\IEEEauthorblockA{The University of British Columbia \\
Vancouver, Canada \\
msalehi@cs.ubc.ca}
\and
\IEEEauthorblockN{Karthik Pattabiraman}
\IEEEauthorblockA{The University of British Columbia \\
Vancouver, Canada \\
karthikp@ece.ubc.ca}
}

\maketitle
\bstctlcite{IEEEexample:BSTcontrol}

\begin{abstract}
Robotic vehicles (RVs) are increasingly deployed in safety-critical environments, yet their C and C++ firmware remains vulnerable 
to memory corruption attacks. 
Compiler-based security techniques are well-suited to analyzing and hardening this firmware, 
but applying them requires compiler-compatible artifacts such as LLVM bitcode, which standard RV firmware build systems do not produce.
Prior work sidesteps this by manually extracting artifacts for individual firmware components, such as the PID controller,  
leaving the remainder of the firmware unanalyzed.
%
We present \technique{}, a firmware-agnostic framework that automatically generates whole-firmware compiler-compatible artifacts
for RV firmware without firmware modifications.
\technique{} resolves incompatibilities between standard compiler tooling and RV firmware build systems, 
and provides a unified configuration interface across firmware systems and their sub-platforms.
We evaluate \technique{} on seven RVs spanning both real and simulated platforms across ArduPilot and PX4. 
The generated artifacts cover more than 15K functions and over 93K call edges per firmware, 
supporting security techniques such as whole-firmware callgraph construction and control-flow instrumentation. 
The instrumented firmware completes all missions with no behavioral deviations, confirming that \technique{}'s artifacts are complete and directly applicable to compiler-based security techniques.
Further, \technique{} covers a known vulnerability in PX4 due to its whole-firmware analysis. 
\end{abstract}


\input{Sections/Intro}

\input{Sections/Background}
\label{backsec}


\input{Sections/Design}
\label{designsec}


\input{Sections/Evaluation}
\label{evaluatesec}



\input{Sections/Conclusion}
\label{conclusionsec}

\bibliographystyle{IEEEtran}
\bibliography{references}

\end{document}

%% file: Sections/Intro.tex
\section{Introduction}

Robotic Vehicles (RVs) such as unmanned aerial vehicles (UAVs) are increasingly deployed across safety-critical domains, 
including emergency services, industrial scenarios, and autonomous delivery~\cite{roberts2000autonomous}, 
where they must operate reliably in complex and dynamic environments. RVs consist of hardware sensors that collect physical state, 
control software such as ArduPilot~\cite{ardupilot} that processes this state and computes appropriate commands, 
and actuators that execute those commands to complete an operation.
The safety and integrity of this entire pipeline 
 is critical to the success of the RV's operation.

However, RVs' firmware is vulnerable to various software-level attacks.
For instance, since the firmware is developed using type-unsafe programming
languages such as C and C++, it is prone to memory corruption
vulnerabilities~\cite{MITRErank, szekeres2013sok, kim2023patchverif} (e.g., buffer overflows).
An attacker who exploits such a vulnerability can carry out various memory corruption attacks (e.g., \emph{control-flow attacks}) that manipulate the system's behavior, potentially causing loss of control, mission failure, and safety violations.
Indeed, such attacks have been demonstrated on RVs' firmware, where buffer overflow exploits enable attackers to
manipulate the flight control program~\cite{hooper2016securing,kim2018securing,320271,salehi2026chameleon}.

Prior studies have focused on attack detection~\cite{kim2018securing,320271} 
and attack recovery~\cite{li2025software,salehi2026chameleon} to counter software-level attacks on RVs' firmware.
However, analyzing RVs' firmware for security 
is challenging for two reasons.
First, this firmware consists of hundreds of thousands of lines of code~\cite{ardupilotcode,taylor2021avis} and
second, its file structure differs from conventional operating systems such as Linux. As a result,
standard compilers such as LLVM or GCC~\cite{llvmcomp, gcc} cannot generate the artifacts for analysis.

Consequently, most prior work requires developers to manually generate analysis artifacts (e.g., by identifying the memory layout based on the MCU or memory-mapped I/O locations), which is time-consuming and effort-intensive; as a result, such work covers only specific firmware components, such as the Proportional-Integral-Derivative (PID) controller~\cite{ding2021mini}, rather than the entire firmware.
When only part of the firmware is analyzed, \emph{the effectiveness of any security technique built on that analysis is bounded by that partial coverage}: vulnerability scanners miss bugs in uninstrumented components, debloating removes only a fraction of the true attack surface, and runtime monitors cannot observe attack activity outside their instrumented scope.
This risk is compounded by the hardware constraints of RV platforms: since RV firmware runs as a monolithic application on hardware that lacks an MMU~\cite{kim2018securing}, all components share a single flat address space with no hardware-enforced isolation between them. A vulnerability in any unanalyzed region grants an attacker direct access to the entire system memory, undermining any security technique applied to the analyzed portion.
Therefore, we need a compiler-based framework that automatically generates analysis artifacts for the entire RV firmware, enabling security analyses from vulnerability detection to runtime attack monitoring.

To address this gap, we propose \technique{}, a framework that automatically generates compiler-compatible artifacts from RV firmware 
(i.e., bitcode and LLVM Intermediate Representation (IR) files), enabling a broad range of compiler-based security analyses without requiring manual effort from developers. 
\technique{} offers three key advantages: (1) it produces whole-firmware compiler-compatible artifacts for widely used compiler infrastructures, 
specifically the LLVM compiler framework~\cite{llvmcomp}, which underlies the vast majority of compiler-based security tools, enabling analysis across all firmware components rather than individual ones;
(2) it is fully automated, eliminating the manual overhead that limits prior work;
and (3) it is device- and firmware-agnostic, making it applicable across different RV platforms
and adaptable to a broad range of security techniques targeting various firmware components.

However, realizing \technique{} is non-trivial and requires addressing two fundamental challenges. 
First, artifact generation must proceed without requiring code modifications or in-depth knowledge of the firmware's internal structure, 
functions, and algorithms. 
Second, it must support different RV firmware systems and their sub-platforms, such as ArduRover~\cite{ardupilotrover}, 
ArduCopter~\cite{ardupilotcopter}, and ArduPlane~\cite{ardupilotplane}, 
which are sub-platforms of ArduPilot~\cite{ardupilot}, each with distinct platform-specific code.

\technique{} addresses the above challenges as follows. 
First, we 
modified gllvm~\cite{gllvm}, a compiler tool written in Go, 
to support RV firmware's build system and automatically generate whole-firmware compiler-compatible artifacts.
Second, we designed an interface with commands that compile and generate the necessary artifacts for different firmware systems 
and their sub-platforms, requiring no modifications to either the autopilot source code or \technique{} itself. 

Overall, security techniques for various purposes, from vulnerability analysis and compartmentalization
to runtime instrumentation and monitoring, can be easily and automatically built on top of \technique{} for different RV firmware.
\textit{To the best of our knowledge, \technique{} is the first framework that enables compiler-based security techniques to work easily 
and automatically on RV firmware.}

\textbf{\textit{Contributions.}} We make the following contributions.

\begin{itemize}
    \item Modify the gllvm compiler and RV firmware's compilation pipeline to support the firmware's build system and generate whole-firmware compiler-compatible artifacts usable across a broad range of security techniques.
    \item Develop \technique{}, a device- and firmware-agnostic, compiler-based framework with a unified configuration interface 
    that generates whole-firmware compiler-compatible artifacts across various RV firmware systems and their sub-platforms 
    without manual effort or knowledge of firmware internals, applicable to both virtual and real RVs.
    \item Evaluate \technique{} on three real and four virtual RVs running ArduPilot and PX4, including their respective sub-platforms, 
    to demonstrate \technique{}'s effectiveness and firmware-agnostic nature.
\end{itemize}

Our main results are as follows.
(1) \technique{} generates complete whole-firmware artifacts, confirmed by deploying
instrumented firmware across both real and simulated RVs with no crashes or behavioral
deviations.
(2) \technique{} enables whole-firmware callgraph construction, with SVF producing callgraphs
spanning more than 15K functions and over 93K call edges per firmware; well-known pruning
heuristics reduce spurious edges by more than 40\%, confirming compatibility with existing security techniques.
(3) \technique{} enables whole-firmware control-flow instrumentation, with custom LLVM passes
identifying up to 7K indirect call sites and more than 20K return instructions per firmware,
and monitoring hooks correctly logging all resolved targets at runtime.
(4) \technique{}'s whole-firmware artifacts cover a real-world memory corruption vulnerability outside the scope of prior partial-analysis 
approaches, confirming the practical security value of whole-firmware coverage. 
(5) Artifact generation takes approximately eight minutes per firmware, producing
artifacts of approximately 30\,MB.

%% file: Sections/Background.tex
\section{Background and Related Work}

\subsection{Software-Level Vulnerabilities and Attacks}
\label{Sec:Back-memory}

RV firmware is implemented in C and C++, languages that offer no built-in memory safety in exchange for low-level hardware control
and execution efficiency, exposing it to a broad range of software-level vulnerabilities~\cite{szekeres2013sok},
including memory corruption bugs such as buffer overflows and use-after-free. 
A successful exploit can corrupt the program state in ways that enable an attacker to take control.
For instance, in \textit{control-flow attacks}, the attacker corrupts code pointers to redirect execution,
such as by overwriting a return address (\textit{backward edge}) or a function pointer (\textit{forward edge})~\cite{szekeres2013sok},
enabling code-reuse attacks such as \textit{Return-Oriented Programming} (ROP)~\cite{shacham2007geometry} and \textit{Jump-Oriented Programming} (JOP)~\cite{bletsch2011jump}.
In \textit{non-control-data attacks}, the attacker instead corrupts security-critical data values,
such as authentication flags or mission parameters, without altering the control flow~\cite{chen2005non, hu2016data}.


In the context of RVs, these vulnerabilities are particularly dangerous. A successful exploit can allow an attacker 
to manipulate flight control algorithms, corrupt mission parameters, or gain full control of the vehicle, 
potentially causing mission failure, physical damage, or harm to people in the vicinity.
Consequently, various security techniques have been proposed and studied for RV firmware, spanning fuzzing~\cite{wang2026adgfuzz,kim2019rvfuzzer},
compartmentalization~\cite{kim2018securing}, and static or dynamic analysis and runtime instrumentation for attack detection or mitigation~\cite{ding2021mini,320271,salehi2026chameleon}, as discussed in \S\ref{sub-sec:related-work}.

\subsection{Robotic Vehicle Autopilot Software}
\label{Sec:Back-RVarch}

\begin{figure}[htbp]
    \centering
    \includegraphics[width=\columnwidth]{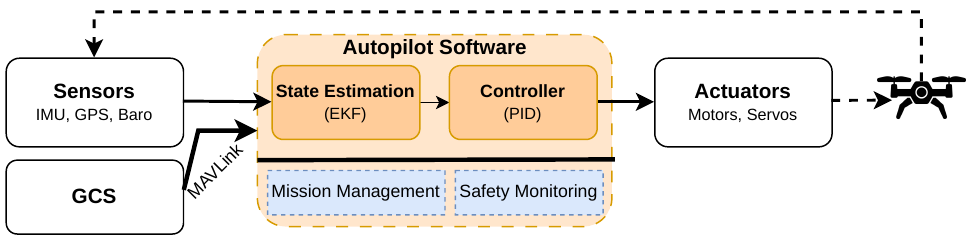}
    \caption{RV Autopilot Control Loop. Sensor data flows through the state estimator and controller within the autopilot software to produce actuator commands, closing the loop through the vehicle's physical dynamics. The GCS exchanges mission commands and telemetry via MAVLink.}
    \label{subfig:autopilot}
\end{figure}

RVs execute their missions through the coordination of autopilot software and onboard hardware. 
As shown in Figure~\ref{subfig:autopilot}, the autopilot software implements the full pipeline from raw sensor data to actuator commands, 
along with higher-level functions such as mission planning and ground communication. 
ArduPilot~\cite{ardupilot} and PX4~\cite{px4} are two of the most widely deployed open-source autopilot platforms, 
each comprising hundreds of thousands of lines of C++ code. 
ArduPilot follows a three-layer architecture consisting of vehicle-specific code (e.g., ArduCopter, ArduPlane, ArduRover), 
a set of shared libraries covering sensor drivers, state estimation, and control algorithms, 
and a Hardware Abstraction Layer (AP\_HAL) that provides portability across different flight controllers. 
PX4 adopts a modular design in which self-contained software modules communicate through uORB, 
a publish-subscribe middleware running over shared memory.

Both platforms operate on a closed-loop control model. 
A task scheduler executes a deterministic sequence of software tasks at fixed rates, including reading sensor measurements, 
running a state estimator such as an Extended Kalman Filter (EKF) to compute the vehicle's position, velocity, and attitude, 
and invoking a controller module such as a Proportional-Integral-Derivative (PID) controller to generate actuator commands. 
Beyond flight control, the autopilot manages ground communication via the MAVLink protocol, 
maintaining telemetry with a ground control station (GCS); mission management, 
which controls autonomous flight modes such as takeoff, navigation, and landing; and safety monitoring, 
including obstacle avoidance and fail-safe responses.

Autopilot firmware runs in both simulated and physical environments. 
Simulation frameworks such as Software-in-the-Loop (SITL)~\cite{ardupilot} and Gazebo~\cite{koenig2004design,gazebo} 
reproduce real-world physics and sensor behavior, enabling safe development and testing without physical hardware. 
In physical RVs, the same firmware is deployed directly on the flight controller.


\subsection{Related Work on RV Security, Goals, and Challenges}
\label{sub-sec:related-work}

There has been substantial work in RVs' security, which we discuss in two representative categories.

\textit{(1) Compartmentalization and Debloating.} Kim et al.~\cite{kim2018securing} proposed MINION,
which enforces per-process memory isolation on real-time microcontrollers, containing the damage a compromised process can cause.
Clements et al.~\cite{clements2017epoxy} proposed EPOXY, which uses LLVM to enforce privilege separation on bare-metal ARM systems via MPU-enforced memory regions and privilege overlays; however, like other compiler-based techniques, it requires LLVM-compatible artifacts that standard RV firmware build systems do not produce.

\textit{(2) Detection and Recovery.} 
Ding et al.~\cite{ding2021mini} proposed Mini-Me, which trains Deep Neural Network (DNN) surrogates of RV controller functions
and runs them in parallel with the real controller, detecting data-oriented attacks
by flagging output divergence.
Li et al.~\cite{li2025software} proposed Gecko, which compartmentalizes CPS application code 
and recovers from attacks 
by replacing the compromised compartment with a stripped-down shadow version that disables the vulnerable feature 
while the rest of the system continues running.
Dash et al.~\cite{dash2025ravage} proposed RAVAGE, a software framework that injects sensor attacks (e.g., GPS spoofing) into ArduPilot and PX4 to evaluate defenses; 
however, RAVAGE targets physical sensor attacks rather than software-level memory corruption, 
and focuses on attack generation rather than enabling compiler-based defenses.

However, almost all prior work targets a specific attack class or individual firmware components, 
and requires manual effort to generate the artifacts needed for analysis; none provides a firmware-agnostic, 
compiler-based infrastructure for automatically producing whole-firmware artifacts across RV firmware and sub-platforms.
This is the focus of our work.

Existing compiler-based security techniques broadly rely on the LLVM framework~\cite{llvmcomp} due to its generality.
Compiling source code with LLVM produces LLVM bitcode (a compact binary intermediate representation) and LLVM IR (its human-readable form),
both serving as direct inputs to LLVM passes~\cite{llvmpass}, compiler plugins that enable a broad range of security operations
such as analysis and instrumentation.

\textit{\textbf{\technique{}'s Goals.}} \technique{} addresses the above problems with three goals: 
(1) Versatility, by generating whole-firmware compiler-compatible artifacts for different security purposes such as analysis and runtime instrumentation; 
(2) Fully automated, requiring no manual effort; 
and (3) Generality, by being firmware- and platform-agnostic, without requiring code changes in the firmware or \technique{}.

\textit{\textbf{Challenges.}} Realizing these goals requires addressing two fundamental challenges in generating compiler-compatible artifacts from RV firmware.
\input{Sections/Motivation}

%% file: Sections/Motivation.tex

\textit{(1) No embedded bitcode in the default build.}
Both ArduPilot and PX4 are built with the standard system compiler, which does not embed
LLVM bitcode into the compiled binary.
Consequently, applying the standard extraction step (e.g., \texttt{get-bc}~\cite{gllvm}) to a
regularly built firmware binary finds nothing to extract, and no LLVM-based
analysis tool can be run on the firmware without first changing how it is compiled.

\textit{(2) Gllvm incompatibility with RV firmware.}
To overcome the first challenge, one can compile the firmware using gllvm~\cite{gllvm}, 
which wraps the system compiler with \texttt{gclang}/\texttt{gclang++} to generate bitcode alongside object files during compilation.
WAF~\cite{waf,wafbook} is a Python-based build automation system used by ArduPilot 
that manages the entire compilation process from a single centralized build directory.

However, gllvm requires two invariants to hold: (1) each source file's compiled object file must share the same base name as its source file, 
and (2) compilation must be issued from the same directory where the object file resides.

ArduPilot's WAF build system violates both. It assigns different names to object files after compilation 
(e.g., \texttt{filename.cpp.0.o} instead of \texttt{filename.o}), 
and issues all commands from a single build directory rather than from each source file's directory. 
Furthermore, RV firmware spans hundreds of modules across many directories, often with identical source file names, 
whose bitcode files get silently overwritten. 
These violations make gllvm fail to compile and build the firmware and its artifacts.
PX4 introduces a further challenge: its CMake build generates source files
(e.g., uORB message headers) mid-build, so a wrapper applied at link time
misses those generated sources and produces bitcode with unresolved symbols.
Addressing these incompatibilities requires modifying gllvm's core artifact resolution logic, as they stem from fundamental differences between gllvm's assumptions and RVs' firmware build conventions.

As a result, prior work sidesteps it by manually either
extracting specific firmware components for analysis or determining memory-mapped I/O locations
and memory layout, which depends on the MCU type and is difficult because memory boundaries between processes in the shared, 
monolithic memory space are hard to identify accurately~\cite{kim2018securing}.
For instance, Mini-Me~\cite{ding2021mini} instruments only the PID controller and EKF,
and similar techniques target individual modules rather than the full firmware.
A security technique built on partial artifacts is bounded by that coverage
and cannot achieve complete protection.
\technique{} addresses both challenges by modifying gllvm to correctly handle
ArduPilot's WAF conventions and by providing a unified interface that generates
complete LLVM bitcode across ArduPilot, PX4, and their sub-platforms,
without modifying the firmware and \technique{} code, enabling compiler-based security techniques to cover the entire firmware without manual effort.

%% file: Sections/Design.tex
\section{\technique{} Design}

We design \technique{}, a compiler-based framework that 
(1) compiles RVs' firmware and builds whole-firmware compiler-compatible artifacts automatically without manual effort
or modifications to the autopilot software or \technique{} implementation.
(2) allows users (RV developers, researchers, etc.) to use the generated artifacts for different purposes such as code analysis,
instrumentation, or debloating.
(3) is device- and firmware-agnostic and can generate compiler-compatible artifacts for various RV platforms without
requiring knowledge of the RV platform or the autopilot software.

\begin{figure}[htbp]
    \centering
    \includegraphics[width=\columnwidth]{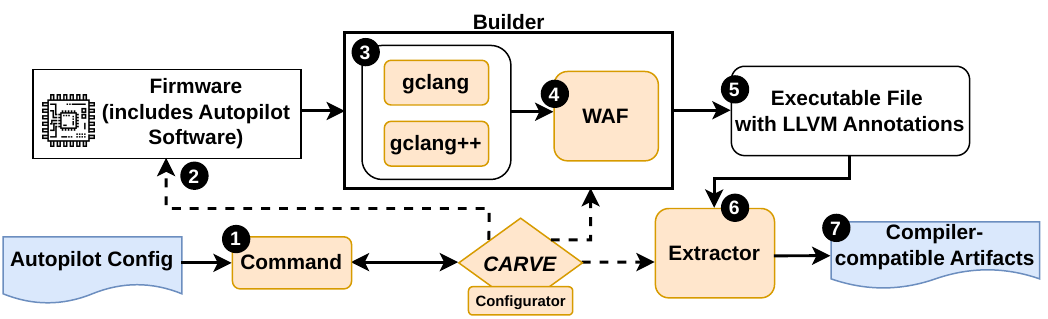}
    \caption{Components of \technique{} and its workflow.}
    \label{fig:CARVE}
\end{figure}

In the following, we first explain each component of \technique{} (\S\ref{subsec:design-components}), shown in Figure~\ref{fig:CARVE} (highlighted in orange and blue),
then its workflow (\S\ref{subsec:design-workflow}),
and finally discuss how \technique{} integrates with other techniques (\S\ref{subsec:design-integration}).

\subsection{\technique{} Components}
\label{subsec:design-components}

\textbf{\textit{Autopilot Config.}}
The Autopilot Config is a configuration file through which users specify the target firmware
(e.g., ArduPilot or PX4) and its sub-platform (e.g., ArduCopter, ArduPlane, ArduRover).
\technique{} reads this file to locate the firmware's build system, resolve its structure files,
and configure the compilation pipeline accordingly, requiring no knowledge of the underlying platforms or autopilot software internals from users.
By updating this configuration file, developers can extend \technique{} to different RV platforms.

\textbf{\textit{Configurator.}}
\technique{} includes a Configurator that reads the Autopilot Config and sets up the build environment for the target firmware and sub-platform.
It resolves the firmware's directory structure, sets the required environment
variables and compiler flags, and prepares the build system so that the Builder can invoke
the modified gllvm without manual configuration.
This component encapsulates the platform-specific setup logic, keeping the rest of \technique{}
agnostic to the underlying autopilot software.

\textbf{\textit{Builder.}}
The Builder takes the RV firmware and \technique{}'s build information as input and compiles
them using the modified gclang and gclang++, Go-based compiler wrappers from our modified
gllvm, producing an executable with compiler-based annotations.
It drives the firmware's native build system by substituting its default compiler with these
wrappers, ensuring the firmware builds with the required annotations embedded, 
which a standard build does not produce (e.g., GCC~\cite{gcc}).
The resulting annotated executable serves as the input to the Extractor.

\textbf{\textit{Extractor and Compiler-compatible Artifacts.}}
\technique{}'s Extractor takes the annotated RV firmware executable from the Builder
and extracts its embedded bitcode to produce compiler-compatible artifacts, specifically
a complete LLVM bitcode file for the target RV firmware and its sub-platform, covering
all its components and libraries. 
These artifacts, in the form of LLVM bitcode (.bc) and IR files, are directly compatible 
with standard LLVM-based tools and serve as the foundation for compiler-based security
techniques such as static and dynamic analysis, instrumentation, and debloating.

\subsection{Workflow of \technique{}}
\label{subsec:design-workflow}
\technique{} is implemented in Python, Go, and C++.
The Configurator and build scripts are implemented in Python, while the modified gllvm,
which provides the gclang and gclang++ compiler wrappers, is written in Go.
\technique{} uses YAML for autopilot configurations. 
The Extractor, implemented in Python, uses our modified gllvm to process the annotated executable and recover
the complete compiler-compatible artifacts.
Security techniques can be built on top of these artifacts as LLVM passes in C++ (\S\ref{subsec:design-integration}).

Figure~\ref{fig:CARVE} shows the workflow of \technique{}.
This workflow assumes Go and our modified gllvm are already installed, which can be done using our provided Python setup script.
\circnum{1} First, the user starts \technique{} with a command specifying the firmware, platform, frame, and board type
(virtual or real). Listing~\ref{lst:carve-cmd} shows the command for ArduPlane quadplane, a sub-platform of ArduPilot, on a virtual RV, where the flags correspond to firmware (\texttt{-f}), platform (\texttt{-p}), frame (\texttt{--frame}), board (\texttt{-b}), and type (\texttt{-t}).

\begin{lstlisting}[style=bashstyle, caption={\technique{} command for arduplane quadplane on a virtual RV.}, label={lst:carve-cmd}]
python carve.py -f ardupilot \
                -p arduplane --frame quadplane \
                -b sitl -t virtual
\end{lstlisting}


The command-line arguments complement the YAML configuration file, which manages environment paths, compiler flags, and platform details, 
and together they are passed to the Configurator to set up the build environment.

\circnum{2} \technique{} then invokes the Configurator, which processes the YAML
file and command-line arguments to resolve the firmware's directory structure and
configure the build environment.
It performs a coordinated environment setup, configuring compiler flags and environment
variables while preparing the firmware's native build system to substitute its default
compiler with gclang and gclang++.
The build environment is now fully configured for the target firmware and sub-platform,
requiring no further input from the user.

In the next two steps (\circnum{3} and \circnum{4}), the Builder channels the entire
firmware compilation through gclang, gclang++, and WAF, with every source file, including all components and libraries, compiled according
to the autopilot configuration and passing through the modified wrappers.
\circnum{5} The outcome is the firmware executable with embedded LLVM annotations,
enabling the Extractor to recover the full firmware bitcode.

In steps \circnum{6} and \circnum{7}, the Extractor then processes the generated file, 
producing a complete set of compiler-compatible artifacts
that capture the target firmware in a form directly accessible to LLVM-based techniques.
Finally, users can build security techniques on top of them, as discussed in \S\ref{subsec:design-integration}.

\subsection{Integration of \technique{} in Other Work}
\label{subsec:design-integration}

\technique{}'s compiler-compatible artifacts open the door to a broad range of
security techniques, from leveraging pre-built frameworks for analysis and graph
generation to writing custom LLVM passes for specific purposes such as instrumenting
target locations for runtime monitoring.
In the following, we briefly discuss two of these capabilities and how \technique{} integrates with them, 
though \technique{} supports others that we do not cover in this paper due to space constraints.

\textit{\textbf{Program Dependence Graph \& SVF.}}
A Program Dependence Graph (PDG)~\cite{ferrante1987program} represents both data
and control dependencies between program statements, offering a structured view of
how values and execution flow propagate through the code.
SVF~\cite{sui2016svf} builds on LLVM to perform interprocedural static value-flow
analysis, tracking how values propagate across function boundaries at the
whole-program level.
Together, they are a powerful foundation for analyses 
that need understanding of 
program structure and data flow.

\noindent\begin{minipage}{\columnwidth}
\begin{lstlisting}[style=bashstyle, caption={Modified SVF on \technique{}'s generated bitcode.}, label={lst:svf}]
#Generate callgraphs using modified SVF
spa -condition-cfg <firmware>.bc #e.g.,arduplane.bc
spa -simple <firmware>.bc
\end{lstlisting}
\end{minipage}

\technique{} feeds its compiler-compatible artifacts directly into these tools,
enabling whole-firmware dependency analysis to identify
isolation boundaries, remove inactive code, and reason about data flows.
Previously, such analyses were limited to individual firmware components due to
incomplete bitcode coverage; with \technique{}, they extend across all sub-platforms,
libraries, and generated sources, substantially broadening their reach and effectiveness.
Listing~\ref{lst:svf} shows an example of running modified SVF~\cite{ghavamnia2020temporal} on \technique{}'s generated
bitcode to produce callgraphs; pruning heuristics applied to the output are discussed in \S\ref{subsec:effectiveness}.
Users can further write their own analyses on top of SVF's output to address
specific security needs (e.g., signature-based pruning heuristics).

\textit{\textbf{Customized Compiler Passes.}}
Users can write custom LLVM passes in C++~\cite{llvmpass}, 
which traverse and transform the firmware's IR at the function or instruction level (e.g., module or function pass), 
to address specific security needs.
\technique{}'s compiler-compatible artifacts can be used as direct input to such passes, 
enabling compiler-based analyses and transformations across the full firmware.
For instance, a pass can locate all call sites into security-critical modules 
such as the PID controller or EKF and insert lightweight monitoring hooks around them 
to detect data-oriented attacks or unauthorized control-flow deviations at runtime (see Section~\ref{subsec:effectiveness}). 

%% file: Sections/Evaluation.tex
\section{Evaluation}

\subsection{Experimental Setup}
\label{subsec:experimental}

\begin{figure}[h]
    \centering
    \begin{subfigure}[b]{0.20\columnwidth}
        \centering
        \includegraphics[width=1.2cm,height=1cm]{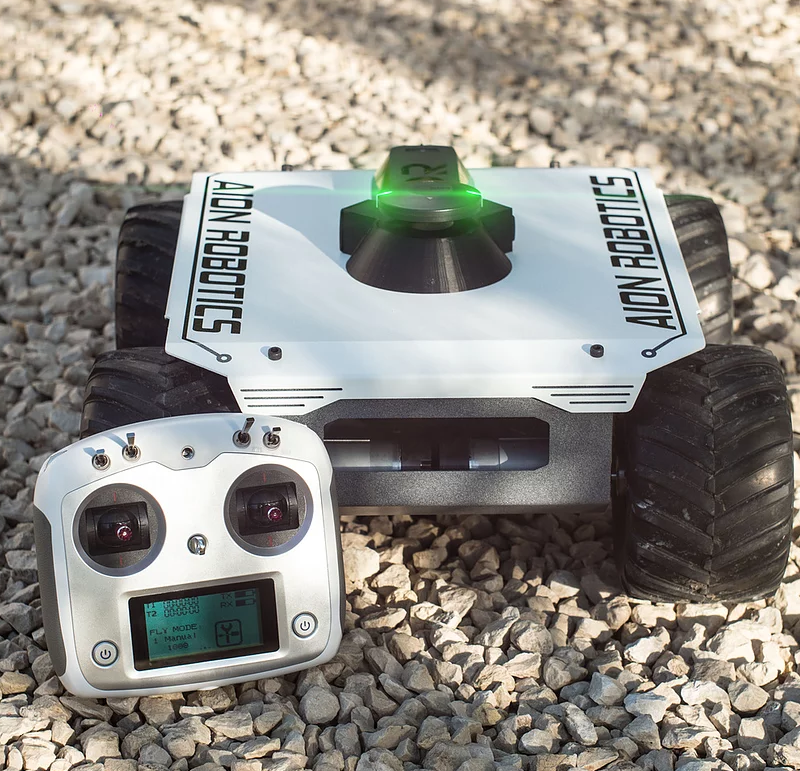}
        \label{fig:aionrover}
    \end{subfigure}
    \hspace{5pt}
    \begin{subfigure}[b]{0.20\columnwidth}
        \centering
        \includegraphics[width=1.2cm,height=1cm]{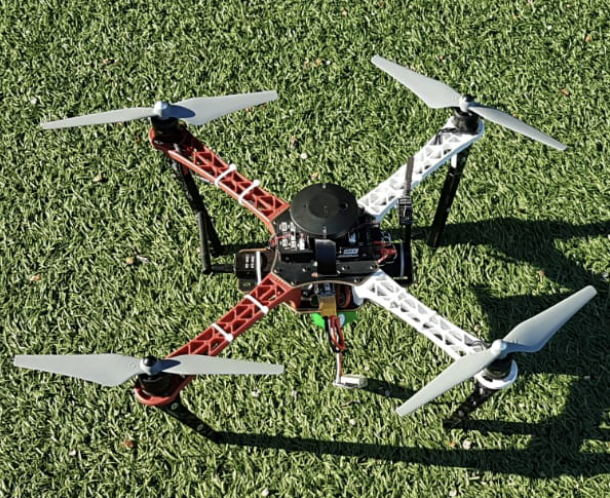}
        \label{fig:pixhawkdrone}
    \end{subfigure}
    \hspace{5pt}
    \begin{subfigure}[b]{0.20\columnwidth}
        \centering
        \includegraphics[width=1.2cm,height=1cm]{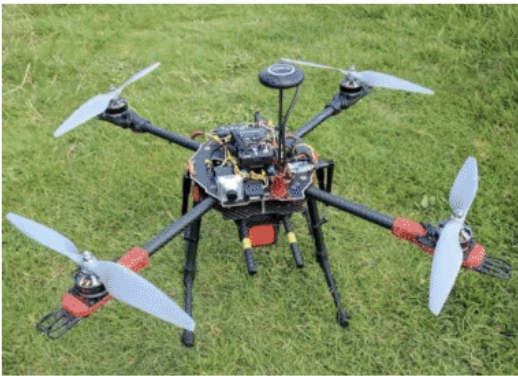}
        \label{fig:tarotdrone}
    \end{subfigure}
    \caption{Real RVs: Aion Rover, Pixhawk drone, Tarot drone.}
    \label{fig:rvplatforms}
\end{figure}

\textbf{\textit{Subject RVs.}}
We evaluate \technique{} on seven RVs to demonstrate its effectiveness and firmware-agnostic nature, 
covering both simulated and real environments across ArduPilot~\cite{ardupilot} and PX4~\cite{px4}, 
two popular open-source autopilot platforms.
For simulation, we use four virtual RVs: (1) ArduPilot's ground rover (ArduRover)~\cite{ardupilotrover}, 
(2) ArduPilot's quadplane (ArduPlane)~\cite{ardupilotplane}, (3) ArduPilot's quadcopter (ArduCopter)~\cite{ardupilotcopter}, 
and (4) PX4's quadcopter (PXCopter)~\cite{px4quadrotor}.
ArduRover, ArduPlane, and ArduCopter use ArduPilot v4.6.3; PXCopter uses PX4 v1.16.0.
We also evaluate \technique{} on three real RVs shown in Figure~\ref{fig:rvplatforms}: 
(1) Aion Rover~\cite{aionr1}, (2) a Pixhawk-based DIY drone~\cite{meier2011pixhawk}, and (3) a Tarot drone~\cite{tarot}.
Simulations use APM SITL (Software-In-The-Loop)~\cite{ardupilot}, Gazebo~\cite{gazebo}, and QGroundControl~\cite{qgroundcontrol}.
For real RVs, users specify the target board type (e.g., CubeBlack) in \technique{}'s
configuration file (\S\ref{subsec:design-workflow}); \technique{} then generates the
firmware artifacts for that board, and the resulting executable is deployed to the
physical RV after the desired compiler-based technique is applied.

\textbf{\textit{Test Environments and Missions.}}
We evaluated \technique{} on more than 100 missions with varying trajectories, durations, and distances, 
including polygonal, straight-line, circular, and mixed paths, to evaluate two aspects of \technique{}, detailed in \S\ref{subsec:effectiveness}.
First, we recompile the generated artifacts including bitcode back into firmware executables to verify completeness,
confirming the artifacts retain all features and libraries (\textbf{\textit{Artifact Completeness}}).
Second, we demonstrate \technique{}'s effectiveness by using its artifacts across subject RVs for two security analysis tasks: 
whole-firmware callgraph generation via SVF and control-flow instrumentation via custom LLVM passes (\textbf{\textit{Artifact Applicability}}).
While \technique{}'s artifacts support a broad range of security analyses, we focus on these two representative tasks 
in \S\ref{subsec:effectiveness} to demonstrate its applicability.


\subsection{Effectiveness of \technique{}}
\label{subsec:effectiveness}

\begin{figure}[h]
    \centering
    \begin{subfigure}[b]{0.48\columnwidth}
        \centering
        \includegraphics[width=\linewidth,height=2.5cm]{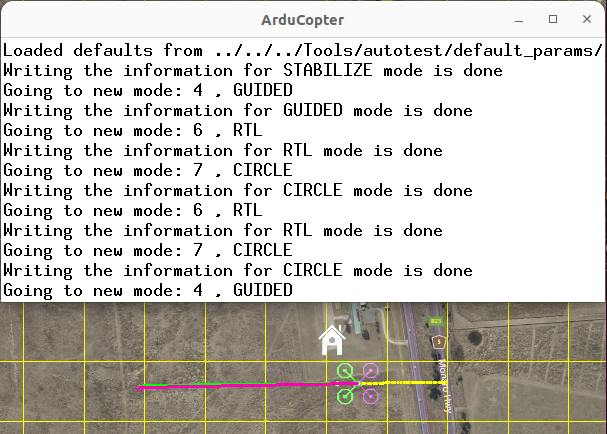}
    \end{subfigure}
    \hfill
    \begin{subfigure}[b]{0.48\columnwidth}
        \centering
        \includegraphics[width=\linewidth,height=2.5cm]{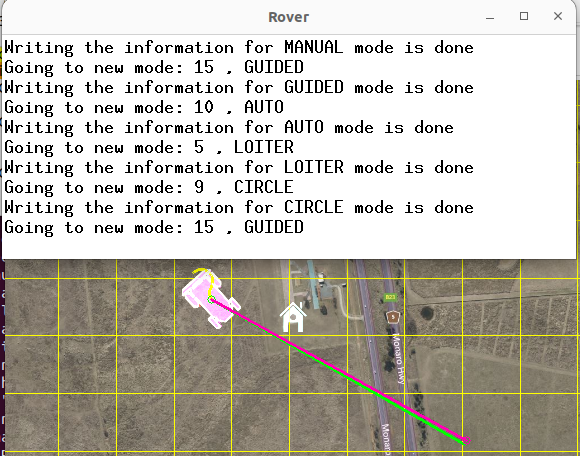}
    \end{subfigure}
    \caption{Example missions for ArduCopter (left) and ArduRover (right) with captured mode transition logs.}
    \label{fig:missions}
\end{figure}

\begin{figure}[h]
    \centering
    \begin{subfigure}[b]{0.30\columnwidth}
        \centering
        \includegraphics[width=\linewidth,height=2cm]{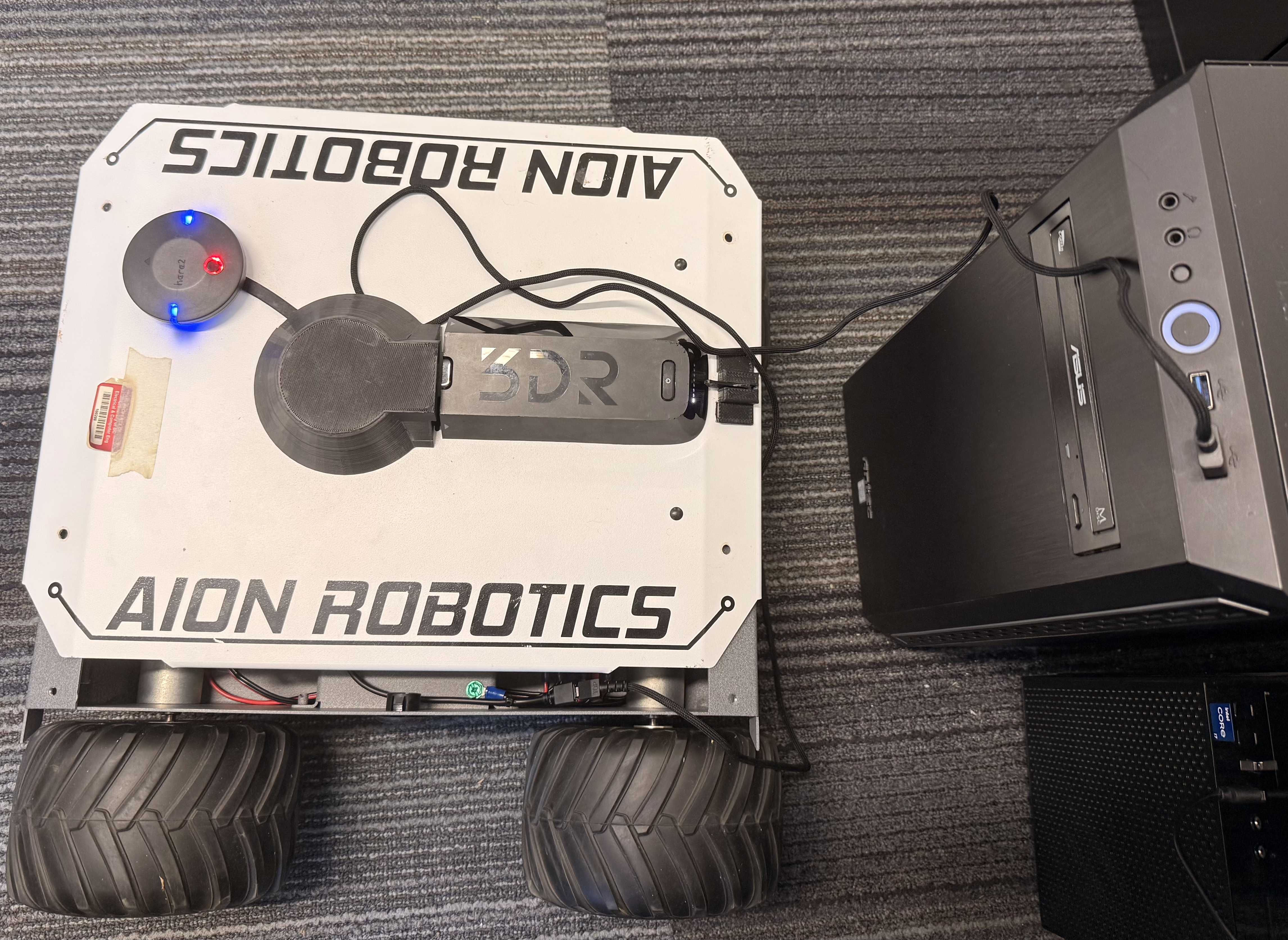}
    \end{subfigure}
    \hfill
    \begin{subfigure}[b]{0.30\columnwidth}
        \centering
        \includegraphics[width=\linewidth,height=2cm]{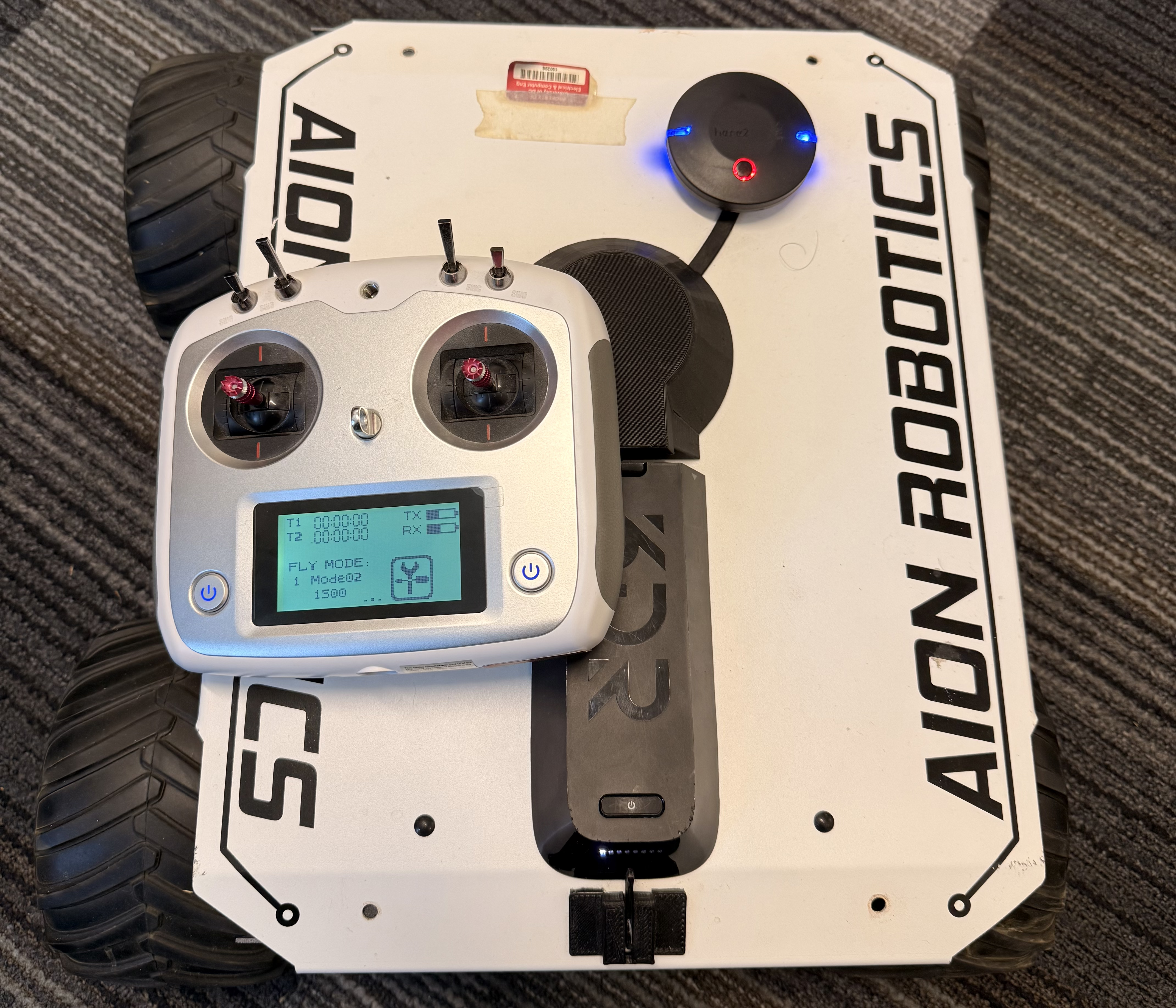}
    \end{subfigure}
    \hfill
    \begin{subfigure}[b]{0.35\columnwidth}
        \centering
        \includegraphics[width=\linewidth,height=2cm]{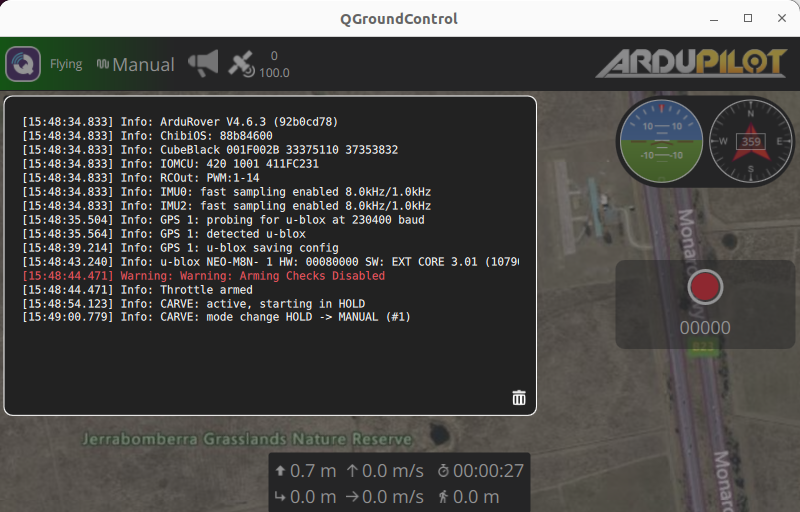}
    \end{subfigure}
    \caption{Real RV evaluation: deploying \technique{}'s instrumented firmware to the Aion Rover (left), rover with RC transmitter during the mission (middle), and GCS log showing \technique{}'s captured mode transition from \texttt{HOLD} to \texttt{MANUAL} (right).}
    \label{fig:realrv}
\end{figure}

\textbf{\textit{Artifact Completeness.}}
To verify completeness, we generate \technique{}'s artifacts, apply a custom LLVM pass to instrument a key function 
(e.g., \texttt{set\_mode\_by\_number}) responsible 
for managing RV operational modes (e.g., \texttt{TAKEOFF} or \texttt{GUIDED}), and recompile the resulting bitcode back 
into firmware executables for the subject RVs.
We then deploy the recompiled instrumented firmware on the RVs and execute the missions across all platforms.
The instrumented firmware successfully completes every mission, with all mode transitions correctly detected and logged at runtime,
and no behavioral deviations observed relative to the original uninstrumented firmware.
Figure~\ref{fig:missions} shows example missions for ArduCopter and ArduRover with their captured mode transition logs,
demonstrating \technique{}'s firmware-agnostic nature.
Figure~\ref{fig:realrv} also demonstrates the Aion Rover and its GCS log; \technique{}'s instrumentation
correctly detects the \texttt{HOLD}~$\to$~\texttt{MANUAL} mode transition on the physical rover.
Results across the remaining real RVs are consistent; we show the Aion Rover as a representative case.
This confirms that \technique{}'s artifacts faithfully capture the complete firmware including all components, libraries,
and generated sources, and are hence suitable as a foundation for compiler-based security techniques for RVs.

\textbf{\textit{Artifact Applicability.}}
To demonstrate that \technique{}'s artifacts are directly usable for security analyses, we apply them to two tasks across subject RVs.

\textit{(1) Whole-Firmware Callgraph.}
We run SVF on \technique{}'s generated bitcode to produce whole-firmware callgraphs for each platform.
The callgraphs span all components, libraries, and generated sources, a coverage that prior partial-analysis approaches, 
which targeted individual components such as the PID controller, could not achieve.
Table~\ref{tab:effectiveness} summarizes the results.
Each firmware contains more than 15K functions and over 93K call edges, highlighting the scale 
at which \technique{} operates and the impracticality of manual or ad-hoc analysis.

\begin{table}[htbp]
    \caption{Whole-firmware callgraph and artifact statistics generated by \technique{} across all subject RVs.}
    \label{tab:effectiveness}
    \centering
    \resizebox{\columnwidth}{!}{%
    \begin{tabular}{cccccc}
        \toprule
        \textbf{RV System} & \textbf{Target} & \shortstack{\textbf{Nodes}\\\textit{\scriptsize(\# Functions)}} & \textbf{Edges} & \textbf{+Heuristics} & \shortstack{\textbf{Artifact Size (MB)}\\\textit{\scriptsize(with debug info)}} \\
        \specialrule{\heavyrulewidth}{0pt}{0pt}
        \multirow{2}{*}{ArduRover}  & Virtual               & 20,334 & 115.4K & 56.8K & 34.2 \\
        \cdashline{2-6}
                                       & Aion Rover    & 15,768 & 93.3K  & 48.1K & 20.2 \\
        \specialrule{\lightrulewidth}{1pt}{1pt}
        ArduPlane                      & Virtual               & 21,767 & 121.4K   & 62.8K & 36.5 \\
        \specialrule{\lightrulewidth}{1pt}{1pt}
        \multirow{2}{*}{ArduCopter} & Virtual               & 21,827 & 104K   & 61.8K & 36.3 \\
        \cdashline{2-6}
                                          & Pixhawk, Tarot & 17,043 & 97.8K     & 53.2K & 21.8 \\
        \specialrule{\lightrulewidth}{1pt}{1pt}
        PXCopter                    & Virtual               & 21,940 & 180.7K & 98.5K & 32.2 \\
        \bottomrule
    \end{tabular}}
\end{table}

To validate \technique{}'s artifacts as a practical foundation for security analyses on RV firmware,
we applied two well-known pruning heuristics to the generated callgraphs~\cite{320271,ghavamnia2020temporal}.
SVF uses Andersen's points-to analysis~\cite{andersen1994program}, which over-approximates indirect call sites 
by conservatively treating any function whose address is ever taken as a potential callee, producing spurious edges.
The first heuristic, \textit{signature-based pruning}, removes edges to indirect call targets whose argument count 
or types are incompatible with the call site signature.
The second, \textit{address-based pruning}, removes edges to functions whose address is taken only in code unreachable from the program entry point,
as no reachable code can ever produce a pointer to them.
Together, they reduce the number of call edges by more than 40\% (shown in the \textit{+Heuristics} column of Table~\ref{tab:effectiveness}),
confirming that \technique{}'s artifacts are directly compatible with existing compiler-based security techniques without modification.


\textit{(2) Control-Flow Instrumentation.}
We developed two additional LLVM passes on \technique{}'s whole-firmware artifacts.
The first statically iterates over all firmware functions and identifies all indirect call sites and return instructions across 
the entire firmware, where control flow is resolved at runtime.
The second pass then instruments each identified site with a lightweight monitoring hook that logs the resolved target at runtime,
enabling detection of unauthorized control-flow transfers such as those arising from function-pointer hijacking~\cite{bletsch2011jump} 
and return-oriented programming attacks~\cite{shacham2007geometry}.
This whole-firmware instrumentation is only feasible with \technique{}'s artifacts, 
as a per-component approach would miss indirect calls crossing component boundaries, 
leaving a significant portion of the firmware's control flow unmonitored.

Applying these passes to \technique{}'s whole-firmware artifacts, we make two key observations.
First, the number of functions enumerated by the custom passes matches the SVF
callgraph results in Table~\ref{tab:effectiveness}, independently confirming
that \technique{}'s artifacts provide a complete and consistent view of the firmware.
Second, 
the first pass identifies 
an average of 6K indirect call sites and
20K return instructions across the subject RVs.

Once instrumentation by the second pass is complete, we ran the RVs with the missions discussed in \S\ref{subsec:experimental} 
to answer two questions.
First, can the instrumented firmware complete the missions without crashing or stalling?
Second, does the instrumentation correctly log the resolved target addresses of the identified indirect call sites and return instructions?

We observed that the instrumented firmware successfully completes all missions across subject RVs with no crashes, stalls, 
or behavioral deviations relative to the original firmware, confirming that the instrumentation imposes no correctness overhead.
Further, the monitoring hooks correctly log all resolved targets at runtime for every identified indirect call site and return instruction, 
confirming that \technique{}'s artifacts enable monitoring of the full firmware control-flow surface.

\textbf{Real-World Vulnerability.}
Listing~\ref{lst:overflow} shows CVE-2025-15150~\cite{cve202515150,px4issue26118}, 
a stack buffer overflow in PX4's MAVLink log handler.
The handler reads log filenames from \texttt{logdata.txt}
into the 60-byte \texttt{LogEntry::filepath} field using an unbounded \texttt{sscanf},
so an overlong filename overflows the buffer;
it remains unpatched in the latest stable release (v1.17.0)
and was first fixed in the v1.18.0 pre-releases~\cite{px4fix}.
This code lies in the MAVLink subsystem, outside the critical controller functions (e.g., PID, EKF)
targeted by prior partial-analysis approaches~\cite{ding2021mini}, which therefore do not cover it.
\technique{}'s whole-firmware bitcode for PXCopter contains the vulnerable function,
and SVF's callgraph reaches it from \texttt{main} in 10 calls through the MAVLink receiver thread
and the handler for incoming \texttt{LOG\_REQUEST\_DATA} messages,
a path entirely outside the controller functions these approaches target. 
CVE-2025-15150 contains two vulnerable functions; \technique{} covers both, and we focus on one here for brevity.
\textit{This demonstrates that \technique{}'s whole-firmware coverage spans vulnerabilities that partial-analysis approaches inherently miss.}

\noindent\begin{minipage}{\columnwidth}
\begin{lstlisting}[style=bashstyle, language=C++, caption={Stack buffer overflow in PX4 (CVE-2025-15150).}, label={lst:overflow}]
struct LogEntry { /*...*/ char filepath[60]; };
bool MavlinkLogHandler::log_entry_from_id(/*...*/){
// ...
if (sscanf(line, "%" PRIu32 " %" PRIu32 " %s",
    &(entry->time_utc), &(entry->size_bytes),
    entry->filepath) != 3) {   // no width limit
    PX4_DEBUG("sscanf failed");
    continue; }
// ...
}
\end{lstlisting}
\end{minipage}

\textbf{Real-World Adoption.} Beyond the two tasks above, \technique{}'s artifacts have served as the foundation
for three techniques in prior and concurrent work, none of which presented \technique{}
as a standalone contribution.
The first, called RVDebloater~\cite{320271}, uses \technique{}'s artifacts to profile functions executed per
RV mode and restrict unrequired code at runtime, reducing
the firmware attack surface.
The second, called Chameleon~\cite{salehi2026chameleon}, leverages \technique{}'s artifacts to identify firmware compartments, extract
their computations for training machine learning surrogates, and replace compromised
compartments to recover from memory corruption attacks.
A third technique uses \technique{} to enforce physics-aware isolation
boundaries across RV firmware compartments.
In each case, whole-firmware coverage was essential: partial artifacts limited to
individual components would have been insufficient for these techniques to operate
across the full firmware.

\subsection{Efficiency of \technique{}}

We measure the efficiency of \technique{} across two dimensions: build-time overhead and artifact memory footprint.
Both are evaluated across all subject firmware discussed in \S\ref{subsec:experimental}.
\technique{}'s artifact generation is an entirely offline process that runs on the
user's machine, independent of the target RV platform; any overhead incurred by
security techniques built on top of \technique{}'s artifacts is specific to those
techniques and is not attributed to \technique{}.
All experiments are conducted on a desktop machine equipped with an
Intel Xeon E-2224 CPU (4 cores, 3.4 GHz) running Ubuntu 22.04 (64-bit).

\textbf{\textit{Artifact Generation Overhead.}}
We compare a \textit{baseline build}, which uses the standard build system with the default compiler,
against a \textit{\technique{} build}, which generates \technique{}'s compiler-compatible artifacts.
On average across all subject firmware, \technique{}'s build takes about 8 minutes compared to about 2 minutes for the baseline. 
This one-time offline cost per firmware enables \technique{}'s compiler-compatible artifacts for any compiler-based security technique
across the entire firmware, requiring no manual effort from developers.

\textbf{\textit{Artifact Memory Footprint.}}
Table~\ref{tab:effectiveness} shows the size of \technique{}'s generated artifacts
per subject firmware in the \textit{Artifact Size} column;
these are offline files 
stored on the developer's machine for use by compiler-based security techniques, not deployed to the RV.
The artifacts include debug information to support compiler-based analyses such as
source-level mapping and line-number attribution.
Across all subject firmware, artifact sizes range from 20.2\,MB to 36.5\,MB with debug 
information, and from 12.9\,MB to 16\,MB without it; \technique{} supports stripping debug information after analysis as an optional post-processing step. 
Once analysis or instrumentation is complete, the artifacts are recompiled into a firmware
executable, either incorporating the applied security modifications or remaining unmodified.
Any resulting size overhead is attributable to the applied security technique, not to \technique{} itself;
recompiling unmodified artifacts produces an executable similar in size to the original firmware,
confirming that \technique{} introduces no deployment overhead.

%% file: Sections/Conclusion.tex
\section{Conclusion}

We presented \technique{}, a firmware-agnostic framework that automatically generates compiler-compatible artifacts
for the entire RV firmware without in-depth knowledge of the underlying platforms or autopilot software internals, and without firmware modifications.
\technique{} addresses fundamental incompatibilities between existing compiler tooling and RV firmware build systems,
and provides a unified configuration interface across ArduPilot and PX4 and their sub-platforms.

We evaluate \technique{} on three real and four simulated RVs across a wide range of missions,
demonstrating its firmware-agnostic nature and the completeness of its generated artifacts. 
We validate \technique{}'s artifacts through custom LLVM-based security analyses and
well-known compiler-based techniques across all subject firmware, producing whole-firmware
coverage spanning more than 15K functions and over 93K call edges per firmware,
confirming compatibility with existing security techniques with no 
behavioral deviations, and covering vulnerabilities missed by partial-analysis approaches, demonstrated by a real-world PX4 vulnerability.
\technique{} establishes a practical, automated foundation that makes the full power of compiler-based security techniques
accessible to RV firmware.  
